\documentclass{fundam}
\usepackage[T1]{fontenc}
\usepackage[utf8]{inputenc}
\usepackage{amssymb,booktabs}
\usepackage[hidelinks]{hyperref}
\usepackage{q8notation}
\hypersetup{pdftitle={The Minimum Size and Classification of Local Identifying Codes in the Binary Eight-Cube},pdfauthor={Yuta Kawakami}}
\begin{document}
\title{The Minimum Size and Classification of Local Identifying Codes in the Binary Eight-Cube}
\author{Yuta Kawakami\\
Doctoral Program in Policy and Planning Sciences\\
University of Tsukuba\\
1--1--1 Tennodai, Tsukuba-shi, 305--8573, Ibaraki, Japan\\
\href{mailto:kami.981108@gmail.com}{kami.981108@gmail.com}}
\runninghead{Y. Kawakami}{Local identifying codes in the binary eight-cube}
\maketitle
\begin{abstract}
A local identifying code dominates a graph and distinguishes the endpoints of each edge by their intersections with the code in their closed neighborhoods. In the binary eight-cube, Duong constructed a 40-word code and proved that 40 is optimal among antipodal codes. We prove that every local identifying code has at least 40 words. Exactly two optimal codes occur up to coordinate permutations and translations. One is total dominating and has 645,120 labelled copies. The other has sixteen isolated codewords and is precisely the orbit that Duong enumerated for his construction, with 26,880 labelled copies. The proof separates a code into its two parity halves and bounds the cost of completing a half to a cover. This reduction permits an exhaustive search that excludes size 39 and classifies the solutions at size 40. The accompanying archive reproduces the searches and checks the SAT contradictions by reverse unit propagation.
\end{abstract}

\section{Introduction}
For the eight-dimensional binary cube, the problem is to find how few selected vertices can dominate the cube and distinguish the endpoints of every edge. Let $Q_n$ be the graph on $\F^n$ with adjacency at Hamming distance one. Write $N(x)$ and $N[x]$ for the open and closed neighborhoods of $x$. For a vertex set $C$, let $I_C(x)=C\cap N[x]$. The set $C$ is a local identifying code if $I_C(x)\ne\varnothing$ at every vertex and $I_C(x)\ne I_C(y)$ for every edge $xy$. We write $M^{\rm L}(n)$ for its minimum possible size.

Herva, Laihonen and Lehtilä introduced this parameter and obtained $35\le M^{\rm L}(8)\le48$ \cite[Table~1]{herva}. Duong narrowed the interval to $36\le M^{\rm L}(8)\le40$ by excluding size 35 and constructing a code of size 40.\footnote{S. M. P. Duong, \emph{A Share-Deficit Bound and a 40-Word Local Identifying Code in the 8-Cube}, preprint and construction, \href{https://doi.org/10.5281/zenodo.24335625}{Zenodo, 2026, doi:10.5281/zenodo.24335625}.} He also proved that 40 is optimal among antipodal codes, which are closed under adding the all-ones word, and enumerated the 26,880 images of his construction.\footnote{S. M. P. Duong, \emph{Local Identifying Codes in the 8-Cube: Unrestricted Bounds and the Antipodal Optimum}, preprint, \href{https://hexagonmath.org/2611.01347v2}{Hexagon 2611.01347, version 2, 2026}.} We exclude size 39 without a symmetry assumption. Since adding words preserves domination and edge separation, this rules out every smaller size as well. We also determine all codes attaining the minimum. We regard two codes as equivalent if one is obtained from the other by a coordinate permutation followed by translation by a binary word.

\begin{theorem}\label{thm:main}
$M^{\rm L}(8)=40$. Up to equivalence there are precisely two optimal codes. Their numbers of isolated words, stabilizer orders and labelled multiplicities are respectively
\[
 (0,16,645120),\qquad (16,384,26880).
\]
In particular, there are 672,000 labelled optimal codes.
\end{theorem}

The lower bound starts with a parity split. A vertex missed by the open neighborhoods of the first half must be selected and isolated in the second half. Section~\ref{sec:parity} also relates the number of holes to the cost of completing a half to a full cover. Section~\ref{sec:catalogue} enumerates small full covers, and Section~\ref{sec:39} shows that any 39-word candidate would have a half completed by that catalogue. The edge conditions then exclude all candidates.

At size 40, the number of isolated codewords separates the possible cases. Sections~\ref{sec:medium} and~\ref{sec:end} rule out all intermediate counts and determine a single orbit at each endpoint, with zero or sixteen isolates. The latter orbit consists of the already enumerated images of Duong's construction. Section~\ref{sec:verify} describes how to replay the searches, check the SAT contradictions, and verify the two representatives directly.

\section{Holes, redundant words and disjoint-neighborhood tests}\label{sec:parity}
Write $P=C\cap V_0$ and $Q=C\cap V_1$, where $V_i$ consists of words of parity $i$. A hole of $P$ is a $y\in V_1$ with $N(y)\cap P=\varnothing$. We call $P$ a full cover if it has no holes. A word $x$ of $P$ is redundant if $P-\{x\}$ has the same holes. A selected word with no selected neighbor is isolated. For $U$ in one parity let $c(U)$ be the fewest open neighborhoods with centers of the opposite parity covering $U$. Define $f(U)$ to be the number of vertices adjacent to at least two elements of $U$.

\begin{lemma}\label{lem:holes}
If $C$ is local identifying and $S,T$ are its sets of isolated words in $P,Q$ respectively, then the holes of $P$ are exactly $T$, and $S$ consists of redundant words of $P$. The minimum size of a full cover containing $P$ is $|P|+c(T)$.
\end{lemma}
\begin{proof}
A vertex with no neighbor in $P$ must dominate itself, making it an isolated element of $Q$. Conversely any isolated element of $Q$ has no neighbor in $P$. If $x\in S$ and an odd neighbor $y$ sees no further element of $P$, then $y\notin Q$ and $I_C(x)=I_C(y)=\{x\}$, a contradiction. Each additional word in a completion must cover holes, and a center already in $P$ covers none.
\end{proof}

For fixed $P,S$ with computed holes $T$, the equations for the other half require $T\subseteq Q$, $N(S)\cap Q=\varnothing$, and $N(x)\cap Q\ne\varnothing$ for $x\in V_0\setminus S$. For each edge $xy$, $x$ even, if $P$ misses $N(y)\setminus\{x\}$ then we also require $Q$ to hit $N(x)\setminus\{y\}$. Indeed the latter two sets partition $N[x]\triangle N[y]$. This is a direct formulation of the original test once the isolates are prescribed.

A perfect parity cover $H$ consists of 16 even vertices whose open neighborhoods partition $V_1$. There are 240 such covers as counted below. Each bin $N(h)$, $h\in H$, has eight slots. Forced words in $T$ and forbidden words in $N(S)$ fix some slots. For the clauses centered at $h$ one can try zero additional words, then every available singleton. If these fail, any two distinct available words meet every nonempty constraint of the form $N(h)$ or $N(h)\setminus\{y\}$. If fewer than two slots remain, the bin is infeasible. Add these local minima across the bins (including the forced words). If this exceeds the available budget $|C|-|P|$, reject. Applying the test for each of the 240 partitions cannot remove a solution.

\begin{lemma}\label{lem:territory}
For a code of size $m$ with $s=|S|+|T|$ isolates one has
\[
256\le 6(m-s)+4\floor{(m-s)/3}+
\min\{5s,\ s+f(S)+f(T)\}.
\]
\end{lemma}
\begin{proof}
An induced component of two codewords would give the same signature to its endpoints. A connected component on $h\ge3$ words has at most $6h+4$ vertices in the union of its closed neighborhoods. Start with an edge, which covers 16 vertices. Add the other words along a spanning tree. Its new vertex, its parent, and the opposite corner of a square through an earlier neighbor of the parent are already covered. Each new closed ball adds at most six vertices. Each isolate has share at most $1+8/2=5$, where a vertex contributes its unit of mass equally to its covering codewords. Alternatively, off the component territories and outside the isolates themselves every vertex needs at least two isolate neighbors, proving the second bound.
\end{proof}

\section{Enumerating parity covers of sizes 16 through 21}\label{sec:catalogue}
Deleting a coordinate identifies each parity with $Q_7$. The open neighbors of an even word become its closed radius-one ball in $Q_7$. All isometries used below act before puncturing, so they permit permutation of the deleted coordinate also. The parity-preserving subgroup has order $128\cdot8!$.

\begin{proposition}\label{prop:census}
Table~\ref{tab:catalogue} gives the complete census of full covers in one chosen parity, up to parity-preserving isometries. Every full cover of size at most 18 contains a perfect cover. A set of size at most 18 cannot have precisely one hole.
\end{proposition}
\begin{table}[!ht]\centering
\caption{Full covers on a fixed parity of the eight-cube. The final row counts types without a perfect subcover.}\label{tab:catalogue}
\small\setlength{\tabcolsep}{3pt}
\begin{tabular}{@{}lrrrrrr@{}}\toprule
size&16&17&18&19&20&21\\\midrule
types&1&1&6&40&523&8,236\\
labelled&240&26,880&1,491,840&55,104,000&1,548,022,560&35,977,038,720\\
without perfect&0&0&0&3&42&1,052\\\bottomrule\end{tabular}
\end{table}

Here is the enumeration proving the proposition. Write $A$ for open cube adjacency and let the excess of a cover $P$ of size $16+k$ at $y$ be $\delta(y)=|N(y)\cap P|-1$. Fold antipodes, writing $\bar y=y+(1,\ldots,1)$ and $v([y])=\delta(y)+\delta(\bar y)$. There are 64 opposite-parity pairs. Generate the 240 extended Hamming codes in that parity using translations and coordinate permutations of the standard code (index the eight coordinates by $\F^3$, and set parity and binary coordinate sum to zero). Each is antipodal and partitions the opposite parity by its neighborhoods. Consequently the eight folded cells of each such $H$ have total excess $k$, so $\sum_{[y]\subset H}v([y])=k$. These constraints are necessary regardless of whether $P$ contains a Hamming code.

Branch over an unfilled equation and enumerate all weak compositions of its remaining demand into its unknown cells. A zero demand fills every remaining cell with zero. Identified values propagate across equations. For $k=5$ it suffices to try one initial weak composition for each orbit of the induced stabilizer of the chosen first equation. The implementation constructs this group by explicit cube isometries. A separate orbit test expands each proposed representative under the translation and coordinate-swap generators. The numbers of orbit types of folded profiles for $k=1,\ldots,5$ are $1,4,10,49,175$.

To recover orientations, let $\ell([y])=\delta(y)-\delta(\bar y)$ for a chosen representative. Try the integers $-v,-v+2,\ldots,v$ at each pair. On antipodally antisymmetric vectors the Hamming eigenspaces have odd degrees, hence adjacency eigenvalues $6,2,-2,-6$. This follows directly on the character $x\mapsto(-1)^{u\cdot x}$, of eigenvalue $8-2\wt(u)$. Thus $A^{-1}=(40A-A^3)/144=(3A-A_3)/24$ on this space, with $A_3$ distance-three adjacency. The last identity counts three-step walks to distances one and three. The corresponding integer numerator has coefficients $3,-1,1,-3$ at distances $1,3,5,7$ between representatives. Test that the recovered opposite differences are $0$ or $\pm1$. The meet-in-the-middle implementation first matches residues modulo 24 on 16 coordinates and checks every coordinate of every match. A value $\pm1$ fixes a singleton center in a folded pair. For all remaining pairs the centers are both present or both absent. Subtract the incidences of fixed singletons from $2+v$ and divide by two to get the exact demands for doubly selected pairs. Branch over these binary variables until every demand is met. This counts all orientations and covers, including the perfect case $k=0$ by direct exact cover.

Independently, for each of the 8,807 supplied sets compute the holes, canonical form and stabilizer by coordinate permutations and translations. Check disjoint canonical keys and that the sum of orbit sizes equals the labelled count just computed at each size. Test inclusion of a perfect subcover directly against the 240 perfect codes. A one-hole set of size at most 18 extends by one word covering the hole to a full cover of size at most 19. Testing all single-word deletions gives the last assertion of Proposition~\ref{prop:census}. The searches in this section are performed by \path{prior/q8_audit.py}.

\section{Excluding a 39-word code}\label{sec:39}
Both domination and edge separation are hitting conditions and persist under addition. It suffices to exclude size 39. We first exclude any such code containing a perfect half-cover $H$. Suppose its even half is $H$ plus $a$ words, with $b=23-a$ odd words. The outside even vertices give $8b\ge112-a$, so $0\le a\le10$. Of the 16 bins of $H$ let $z$ be empty, $t$ singletons, and $d=16-z-t$ contain at least two odd words. Each extra even word touches four bins in two positions each. Separating an empty center from all eight neighbors requires four extras incident with its bin. Separating a singleton center from its unique odd word requires one. Thus $4z+t\le4a$.

Assign each singleton odd word to an extra center incident with it; let $j$ extras receive at least one singleton. Each remaining nonempty bin keeps its odd group. A group of $r$ odd neighbors of the same center covers $8r-F(r)$ distinct even vertices, with $F(r)=r-1+\binom r2$: the common center is repeated $r-1$ times, and each pair repeats one additional, distinct site. All even sites except possibly the $z$ empty centers and $a-j$ unused extras have an odd neighbor. Thus the total within-group loss satisfies $\sum F(r)\le8b-128+z+a-j$. The $j$ groups partition $t$ into parts in $[1,4]$ and the $d$ other groups partition $b-t$ into parts in $[2,8]$. Convexity minimizes the loss for each partition at balanced group sizes. Looping over $a,z,t,j$ leaves only
\[
(a,z,t,d,j)=(4,1,11,4,4),(5,2,10,4,5),(5,3,8,5,4),(5,3,8,5,5),(6,4,7,5,6).
\]
Two empty centers need at least six extras: at distance four each center needs at least two private extras covering directions outside the four differing coordinates, and at least two more for the remaining directions. At distance at least six the centers share no extras. This excludes $a=5$. For $a=6$, in a pair of empty centers each uses four extras, and together they use all six. The pairs of unused extras of distinct empty centers are disjoint, allowing at most three empty centers. For $a=4$, translate the empty center to zero. The four extras partition the coordinates into pairs. The odd group sizes around them are $2,3,3,3$, and those at the four other centers are $2,2,2,2$, since balanced loss attains the entire permitted budget. No repeats occur between groups. The eleven singleton words have weight three, and their repeated incidences at the 28 weight-two sites amount to seven (all at the four extras). Among the remaining four groups, let $u$ be the number of weight-three words and $v$ the number of groups containing two such words. A group of that last kind has one repeated weight-two site: its Hamming center has weight four and its other common neighbor has weight two. Hence $3(11+u)=28+7+v$. No nonnegative integers solve $3u=2+v$ with $v\le u/2$. This excludes perfect subcovers. The short routine \texttt{q8\_perfect\_check.py} verifies the five budget tuples.

For completeness we give the reduction guaranteeing that at least one half of a 39-code extends to a full cover of size at most 21. Put $a=|S|\le b=|T|$ and $s=a+b$. For a mono-parity set $U$ of size $t$ let $D(U)$ consist of sites with odd neighbor count from $U$. Edge-incidence counting gives
\[
|D(U)|+2f(U)\le8t.
\]
Binary adjacency has $A^2=0$ (the diagonal and the common-neighbor counts are even). Thus $D(U)$ is a binary kernel set. Each perfect parity cover in the opposite parity meets $D(U)$ in $t\bmod 2$ sites modulo two. Eight disjoint translates of a perfect cover partition that parity, so for odd $t$ we have $f(U)\le4t-4$. For $t=0,\ldots,7$, enumeration by adjoining a word and taking canonical forms gives the successive maxima $0,0,2,4,8,11,16,22$. The only nonempty kernel sets of size at most 12 are a star of size eight and the symmetric difference of two stars centered at distance two of size twelve. Their values of $f$ are 29 and 44. A small independently regenerable census follows by puncturing to $Q_7$ and splitting one further coordinate. In these coordinates the kernel words are $(X,BX)$ over $\F$, with $B=I+A_6$ and $B^2=I$. For weight at most 12 select the smaller half as $X$ and inspect subsets of $Q_6$ of size at most six up to isometry. The kernel is doubly even: it equals the image (both have dimension 64), and the columns of incidence have weight eight and even mutual intersections.

Lemma~\ref{lem:territory} gives $s\le12$. If $b=10,11,12$ and $a=0$ it requires $f(T)\ge36,41,46$ respectively. A nonzero $a$ in these three cases already fails the same inequality with the bounds just given. The odd bound excludes $b=11$. For $b=12$ the syndrome has size at most four, hence vanishes and the kernel type has $f=44$. For $b=10$ the syndrome is empty or a star. A ten-set cannot be in the doubly even kernel, and a star meets each perfect cover once, contrary to even $b$. Thus $b\le9$.

If $a\le1$, let $Q$ contain the $b$ isolates. On these isolates form a graph by joining, for each site with at least two isolate neighbors, its two smallest such neighbors in a fixed ordering. Removing a stable set from $Q$ preserves its holes: every site covered by isolates alone has at least two, and the chosen pair cannot both be removed. Every clique has a common cube neighbor. To see this, translate a clique vertex to zero. The other vertices correspond to pairwise-intersecting two-subsets, which form a star or three edges of a triangle. In the latter four-vertex configuration the largest two vertices cannot be selected as the first pair at either of their two common neighbors. Each such neighbor sees a third, earlier vertex of the configuration. Hence a maximum stable set of size $\alpha$ can be removed, and the $b$ isolates can be covered by at most the clique partition number $\theta$. By Gyárfás, Sebő and Trotignon \cite[Th.~5.2]{gap}, $\theta\le\alpha+1$ on at most nine vertices. After removal the half has at least 19 words, since it is full without a perfect subcover, or it has exactly one hole. The opposite half therefore extends to size at most $39-|Q|+\theta\le21$.

If $a\ge2$, substitution in Lemma~\ref{lem:territory} leaves $(a,b)=(2,2),(2,3),(2,4),(3,3)$. Their isolates can be covered by at most four centers in total. For $(2,3)$ the required $f$-sum is at least three, so some pair shares a neighbor. For $(2,4)$ the sum is at least eight. If the two-set shares a neighbor then the four-set has an overlapping pair. Otherwise the four-set needs $f\ge8$, so its distance-two graph contains two disjoint edges (a graph on four vertices with no such edges has at most three edges, each with two common neighbors). For $(3,3)$ each three-set must achieve $f=4$ and has an overlapping pair. The $(2,2)$ assertion is immediate. The completion sizes sum to at most $39+4=43$, proving the promised reduction.

Choose a smallest completion $F$ of that half. Each word in $F-P$ has a private neighbor in $F$, since otherwise it could be omitted. It therefore suffices to delete subsets of the initially nonredundant words of each catalogue representative. Discard faces with a perfect subcover or more than nine holes. In each Hamming partition denote by $U$ the $P$-words without a distance-two partner in $P$, by $R$ the redundant $P$-words, and by $V$ sites adjacent to at least two holes of $P$. With $t$ holes the necessary bin bound is
\[
 |Q|\ge 16+t+|H\cap U|-|H\cap R|-|H\cap V|.
\]
Indeed every hole is forced into $Q$. At a bin center outside $P$ one further neighbor is needed unless two holes already occupy the bin: a lone forced isolate and its neighbor must be separated. A nonredundant center in $P$ needs at least one neighbor, or at least two if it has no distance-two partner. A redundant center can be isolated. The bin bounds and Lemma~\ref{lem:territory} leave respectively 13, 200, and 557 inequivalent faces of sizes 19, 20, and 21. For every survivor the program checks $c(R)\le21-(39-|P|)$. All holes of the opposite half lie in $R$, so that half occurs in the same census. The only possible split is $19+20$. The two hole-count tests leave 21 ordered type pairs. The exact edge constraints of Section~\ref{sec:parity} fail for every coordinate permutation and odd relative translation of these pairs. This proves $M^{\rm L}(8)\ge40$.

\section{Intermediate numbers of isolated words}\label{sec:medium}
We now fix $|C|=40$. Table~\ref{tab:isolate} gives the proof partition. A computation of representatives alone need not exhaust the cases; we give the completion thresholds that force a candidate into each search.

\begin{table}[!ht]\centering\caption{The searches at size 40. Rooted means that a required isolate in the half is fixed.}\label{tab:isolate}
\begin{tabular}{r p{.61\linewidth}r}\toprule
isolates&exhaustive reduction&classes\\\midrule
0&two full parity covers, paired with the isolated-edge test&1\\
1&one-hole completion and a rooted full cover&0\\
2&relative placements of two halves at a fixed distance-two hole pair&0\\
3--7&small completions, rooted 22-covers, and small partial packings&0\\
8--10&as above, plus double coverage and removable isolate subsets&0\\
11--12&dense syndromes and twelve certified infeasible formulas&0\\
13--15&double coverage and parity syndromes&0\\
16&exact covers by territories of eight three-vertex paths&1\\
$>16$&Lemma~\ref{lem:territory}&0\\\bottomrule\end{tabular}
\end{table}

\subsection{One, two and three isolates}
For one isolate the half containing it is a full cover. The other half has one hole, hence at least 19 words; the full cover has size at most 21. Apply the face and bin tests to all covers through 21, specifying one isolate in the full half. Every surviving rooted full half has 20 or 21 words and the other half then has at most 20 and extends to 21. Translate the isolate and the hole to the same vertex, and try every relative coordinate permutation of the surviving full and punctured halves of complementary sizes. The neighborhood tests admit no pair.

For $s=2,\ldots,7$, try every face of every cover through 21 that can arise by deleting initially nonredundant words. Stop once it has too many holes. Choose $S$ among its redundant words and apply the disjoint-bin bounds. Each survivor also satisfies $c(S)\le21-(40-|P|)$, so its mate has a representation in this same list. Table~\ref{tab:faces} lists the surviving parameter triples; a pair requires a reciprocal triple $(40-|P|,|T|,|S|)$. There is no reciprocal pair for $3\le s\le7$.
\begin{table}[!ht]\centering
\caption{Surviving triples $(|P|,|S|,|T|)$ for completion through size 21.}\label{tab:faces}
\begin{tabular}{rl}\toprule
$s$&triples\\\midrule
2&$(19,0,2),(20,0,2),(21,2,0)$\\
3&$(19,0,3),(20,0,3),(20,1,2)$\\
4&$(19,0,4),(20,0,4)$\\
5&$(20,0,5),(20,1,4)$\\
6&$(19,0,6)$\\
7&none\\\bottomrule\end{tabular}
\end{table}
For $s=2,3$ some half extends to 21 since the two completion sizes sum to at most $40+s$. For two isolates only a $19+21$ pairing survives. The two holes of the 19-half are always at distance two; fix them at binary integers 0 and 3. The setwise stabilizer of the pair has $2!\,6!\cdot2=2880$ elements. The independent implementation takes a redundant boundary list of 264 and 82 normalized halves and tries $264\cdot82\cdot2880=62,346,240$ relative placements. It checks bitmasks of the original edge conditions, with no solutions. The corresponding count for the smaller 28-by-82 list is 6,612,480; both give zero.

\subsection{Extending the cutoff by one}
For $4\le s\le7$ no half can extend through size 21 by the reciprocal test. If $S\ne\varnothing$, its redundancy persists in every extension of $P$. A full cover of size 22 with a redundant vertex is obtained by adding one center to a full cover of size 21. Thus there are at most $8236\cdot107=881252$ representative parents to inspect, with repetitions allowed. Delete subsets of their initially nonredundant words as before and restrict to cases in which both minimum completion sizes are at least 22. The independent traversal visits 29,125,335 faces and tests 10,970,236 candidates against the hole and bin constraints. This count includes 3,780 candidates with $S=\varnothing$ and 10,966,456 with $S\ne\varnothing$. None survive. Hence every half containing an isolate has completion size at least 23. The same test through 21 and through 22 gives zero survivors for $8\le s\le10$ (in this range test half sizes down to 15).

If both parities contain isolates, $c(S)+c(T)\ge6$. For $s\le7$ the savings $|S|-c(S)$ and $|T|-c(T)$ sum to at most one. For either isolate set $U$, if its saving is zero then the open neighborhoods are disjoint. If its saving is one, the distance-two graph on $U$ has no two disjoint edges and no triangle, since either would save two centers. Indeed three pairwise distance-two words of one parity share a neighbor. The nontrivial edges must form a star. In the disjoint case remove all of $U$ from its parity half. In the star case retain the center and remove the other $|U|-1$ words. No new hole is created: a site covered only by isolates was covered at least twice, and its two neighbors form a distance-two edge. Thus $c(U)$ words can be removed while preserving the holes in either case. Take the side with more isolates. Its cardinality is at most $17+c(U)$ because the opposite side needs at least 23 words for its full completion. Removing those words leaves a half of size at most 17 with one, two or three holes. Every such set extends to a full cover through 20 by filling each hole separately. Enumerating faces with this many holes in the complete catalogue gives none.

If all isolates are on one parity, their half is full and has at least 23 words. Its mate has size $k=16$ or 17 for $s\le7$, or $15\le k\le17$ for $8\le s\le10$. It has exactly $s$ holes. For this half choose a maximal subfamily of $p$ open balls that are pairwise disjoint. The overlap beyond first coverage is $8k-128+s$. Every remaining ball meets a selected ball in two sites by maximality, hence
\[
2(k-p)\le 8k-128+s .
\]
Generate all distance-four packings down to the implied size threshold by adjoining one center, reducing the intermediate lists by explicit isometries. Extend each packing by words at distance two from a packing center, maintaining the overlap budget. This generates every mate, since every mate admits at least one such maximal packing. For $3\le s\le7$, at $k=16,17$ this search inspects 33 and 4,148 completed occurrences respectively. The bin test leaves none. At $8\le s\le10$ it likewise leaves none at all three $k$.

\subsection{Mixed parities with eight, nine or ten isolates}
For a set $U$ define $a(U)$ to be the largest number of elements one can remove while retaining at least one neighbor at every site originally adjacent to two or more elements of $U$. Removing these $a(U)$ isolates from a candidate parity half creates no holes, by Lemma~\ref{lem:holes}. The mixed split must satisfy
\[
 f(S)+f(T)\ge256-6(40-s)-4\floor{(40-s)/3}-s,\qquad c(S)+c(T)\ge6.
\]
Enumerate all single-parity isolate sets through size seven. Independently check distinct canonical representatives and labelled mass $\binom{128}{t}$ at each size $t$. For each set find $f$ by direct counting, $c$ by minimum neighborhood cover on that set, and $a$ by its definition over subsets. A larger isolate set in a mixed split has size $t=8$ or 9. If $f$ must be at least $L$, it has a seven-subset with $f\ge42L/[t(t-1)]$: for each doubly covered site mark one pair of its neighbors, and retain a uniformly random seven-subset. Its probability of retaining that pair is $42/[t(t-1)]$. Extend all qualifying seven-subsets. Checking the two displayed inequalities on the pairs of these triples of invariants eliminates all cases except a single isolate on the smaller side at $s=10$. On the larger side $U$ every survivor satisfies $a(U)\ge c(U)$. Its half has size at most $17+c(U)$ and has one hole. Removing $a(U)$ gives a set of size at most 17 with the same hole, contradicting Proposition~\ref{prop:census}.

\subsection{Syndromes at eleven through fifteen isolates}
For $s=11,12$ Lemma~\ref{lem:territory} requires $f(S)+f(T)\ge35,40$, respectively. The upper bounds on $f$ at set sizes $8,9,10,11$ are $29,32,34,38$. To check them, size eight with $f\ge30$ must have zero syndrome and the star has $f=29$. At nine use the odd-set bound. At ten a putative $f\ge35$ gives a kernel syndrome of weight at most ten; the star has wrong parity and the original ten-set cannot have zero syndrome. At eleven, $f\ge39$ would yield a star syndrome. Toggling its center gives the size-12 kernel set described above (the alternative size ten is impossible). Deleting that center from the 12-set destroys seven of its 44 doubly covered sites, contradicting $f\ge39$. Indeed the symmetric difference of two distance-two stars has multiplicities six at their centers and two at its other covered sites; each selected word is adjacent to one such center. Together with the small-set maxima this excludes every mixed split.

For each mono-parity isolate set the bound on $|D|$ is 18 or 16, and the syndrome is doubly even, hence has size at most 16. Use the split kernel $(X,BX)$, choosing its smaller half of size at most eight. After fixing a closest pair by translation and permutation, exhaust all such $X$. Up to full cube isometry this gives one syndrome type at weights 8 and 12 and eight at 16 (as well as zero). For fixed syndrome, split the original set into $(X,D_0+BX)$, where $D_0$ is the prescribed syndrome on the first half. Try both half orientations with $|X|\le\floor{s/2}$. Testing size and double coverage leaves one 11-set and three 12-sets. For a surviving $S$, the opposite parity has size $b\ge\ceil{(128-s)/8}=15$. Its upper bound comes from $128-f(S)$ opposite vertices which need a neighbor from the $40-b-s$ nonisolated words of the first parity: a vertex outside their coverage must have at least two isolate neighbors unless it is itself an isolate, and these are all on the first parity. Thus $b\le40-s-\ceil{(128-f(S))/8}$; evaluating the four surviving shapes gives $b\le17$. Encode an indicator variable per vertex, force $S$ and forbid its neighbors. Impose all closed-ball and edge symmetric-difference hitting clauses and open domination on vertices outside $S$. Bound each parity by its size budget with a totalizer. The twelve formulas for $b=15,16,17$ are inconsistent. The replay regenerates a Glucose proof and checks each added clause by reverse unit propagation in a second implementation, including the final contradiction (or an initial empty-clause contradiction at decision level zero).

For $s=15$ one needs $f(S)+f(T)\ge59$, but the odd side costs at least four below $4s$. For $s=14$ the required sum is at least 54; the two syndromes have total weight at most four and vanish, forcing $s$ divisible by four. For $s=13$ the required sum is at least 45 and total syndrome weight at most 14. The odd-size side meets every perfect code oddly in its syndrome, so the syndrome must be a star (a size-12 symmetric difference of stars meets each perfect code evenly). The other syndrome vanishes. If the other side has size eight or twelve, the corresponding $f$-sum is at most $29+11=40$ or $44+0=44$. Otherwise all 13 words lie on one side. Toggling the center of its star syndrome gives a size-12 kernel set since size 14 is impossible. Adding a word to this even-coverage set creates no new doubly covered site, so $f=44$ here also.

\section{The two endpoint classes}\label{sec:end}
With no isolates both halves are full. Every code of this kind is total dominating. In a triangle-free graph a total dominating code distinguishes adjacent vertices precisely when the subgraph on the code has no isolated edge: equal signatures on an edge must be contained in its two endpoints, and total domination then forces both endpoints selected with no further selected neighbors.

If both halves contain a perfect parity cover, the two perfect covers induce 16 disjoint edges. Each extra word sees exactly one vertex of the opposite perfect cover and can repair at most one edge. There are only eight extra words. If exactly one half contains such a cover $H$, let $j$ be its number of extra words. Each meets four different bins at distance two, so at least $16-4j$ bin centers need two opposite neighbors and every bin needs at least one. Hence $|Q|\ge32-4j$ and $|Q|=24-j$, forcing $j\ge3$. The opposite half, without a perfect cover, has size from 19 to 21. Fix each of its $3+42+1052$ representatives and each possible $H$. An odd word which is the unique neighbor in its bin requires an extra even neighbor, and meeting these requirements suffices. The resulting hitting-set search finds no such code within the $24-|Q|$ budget. If neither half contains a perfect cover the sizes are $19+21$ or $20+20$. Test each pair of catalogue types in all relative opposite-parity positions. The isolated-edge test leaves no $19+21$ solution, and a single equivalence class at $20+20$. Canonicalization of its union gives stabilizer 16.

Finally Lemma~\ref{lem:territory} implies $s\le16$. At 16, equality is necessary in the component and isolate bounds: the other 24 words induce eight paths on three vertices, whose territories are disjoint from each other and from the isolate territories. Every neighbor of an isolate must have exactly two isolate neighbors, since $f(S)+f(T)=64$. The two parities of isolates are thus binary kernel sets. If both were nonempty they would be size-eight stars, inconsistent with exact double coverage at their centers. The sixteen isolates all lie on one parity. They form a connected set in the distance-two graph, since any component would itself have zero syndrome and exact double coverage, and no component of size at most eight has this property.

Normalize one isolate to zero. Its four distance-two partners must partition the eight coordinate directions into pairs (any distance-two partner shares exactly two neighbors). Fix the partners to hexadecimal words \texttt{03, 0c, 30, c0}. Whenever a site currently has one selected neighbor, branch on a second; reject a third. Connectedness ensures the process reaches each possible completion, since a closed proper component would have exact double coverage by itself. The only resulting 16-set is the subspace in which each coordinate pair is constant. Its 64 neighbors and its own 16 sites use 80 vertices. The remaining 112 even and 64 odd sites must form eight path territories. A path with even center covers 14 even and 8 odd vertices and the counts reverse for an odd center, so all eight centers are even. Choose among the 16 sites at distance at least four from the isolates eight centers whose open neighborhoods partition the 64 free odd sites. For each choose two odd leaves in one of 28 ways; the two leaves see 14 even vertices. Choose these 14-sets by exact cover of the 112 free even vertices. With fixed isolate space there are sixteen valid completions, transitive under its stabilizer. There are 105 coordinate-pair partitions, distinguished by their weight-two differences, and 16 cosets of each space. This gives $105\cdot16\cdot16=26,880$ codes, recovering the orbit of Duong's example and exhausting the sixteen-isolate case. The zero-isolate orbit has $2^8\,8!/16=645,120$ codes. Direct stabilizer computation gives 384 for the other representative and agrees with the orbit count. This proves Theorem~\ref{thm:main}.

\section{Verification and data}\label{sec:verify}
The preprint and the reproduction archive are available at \href{https://doi.org/10.5281/zenodo.24686918}{Zenodo, doi:10.5281/zenodo.24686918}. The code is archived in \href{https://github.com/kami9811/q8-local-identifying-codes-reproduction/tree/v1.0.0}{release v1.0.0} (commit \texttt{d4948ff}) of the following repository.
\begin{center}
\url{https://github.com/kami9811/q8-local-identifying-codes-reproduction}
\end{center}
\noindent The archive credits Duong and identifies the two files containing his 40-word construction under CC BY 4.0.

Both representatives are given as JSON lists of integers in $[0,255]$, with binary expansion specifying the coordinates. The verifier computes all 256 signatures and tests all 1,024 edges directly. The archive also contains the small-cover catalogue, finite search programs and intermediate count assertions. In the extracted \texttt{q8} directory, run \verb|python3 replay_all.py|.
The driver needs Python 3.10 or later with assertions enabled, a C++17 compiler, and \texttt{python-sat} with Glucose and MiniSat backends. It checks file hashes and runs in a temporary copy. Different implementations are used for the bin/face searches and the two-isolate join. The total-dominating and large-isolate scripts consume the same covering data as the minimum-size proof; the driver compares the separate exceptional donor lists by independently recomputing their canonical representatives. A complete run took 474 seconds on an arm64 Mac with macOS 27.0.1, CPython 3.12.14, Apple clang 21.0.0 and python-sat 1.9.dev25. From the root of the extracted archive, \texttt{python3 independent.py} verifies domination, edge separation and both stabilizers directly, looping over all coordinate permutations and all possible images of a fixed selected word for each stabilizer. The exclusion and completeness claims use the full replay.

\acknowledgements
OpenAI Codex assisted with mathematical derivations, search and verification code, and the preparation of this manuscript. The 40-word construction with sixteen isolates is due to Steven Minh Phat Duong.

\section*{Declarations}
The author received no funding for this research and declares no competing interests.

\bibliographystyle{fundam}
\bibliography{references}
\end{document}